\documentclass[11pt,letterpaper]{article}
\usepackage[margin=1.15in,footskip=32pt]{geometry}
\usepackage{amsmath,amssymb,amsthm}
\usepackage{booktabs,enumitem,microtype}
\usepackage{float,xcolor}
\definecolor{protocolink}{gray}{0.22}
\definecolor{protocolbg}{gray}{0.965}
\newcommand{\protocol}[1]{\textit{#1}}
\NewDocumentEnvironment{protocolfigure}{mmm+b}{%
  \par\begingroup\setlength{\intextsep}{5pt}\begin{figure}[H]
  \refstepcounter{figure}\label{fig:#1}%
  \addcontentsline{lof}{figure}{\protect\numberline{\thefigure}#2}%
  \setlength{\fboxsep}{7pt}%
  \noindent\colorbox{protocolbg}{\begin{minipage}{\dimexpr\linewidth-2\fboxsep\relax}
    \normalfont\fontsize{10}{12}\selectfont
    {\small\scshape Figure \thefigure}\enspace\textbar\enspace
    {\bfseries #2}\hfill{\small Cost $\le$ #3 bits}\par
    \vspace{2pt}{\color{protocolink}\hrule height .5pt}\vspace{3pt}
    \begin{enumerate}[leftmargin=1.6em,label=\arabic*.,itemsep=2pt,parsep=0pt,topsep=0pt,partopsep=0pt]
    #4
    \end{enumerate}
  \end{minipage}}%
  \end{figure}\endgroup
}{}
\setlist[enumerate]{leftmargin=1.7em,itemsep=3pt,topsep=3pt,parsep=0pt}
\usepackage{iftex}
\ifPDFTeX
  \usepackage[T1]{fontenc}
  \usepackage{tgtermes}
\else
\usepackage{fontspec}
\IfFontExistsTF{Liberation Serif}{\setmainfont{Liberation Serif}}{\setmainfont{TeX Gyre Termes}}
\fi
\usepackage[colorlinks=true,linkcolor=black,citecolor=blue,urlcolor=blue]{hyperref}
\hypersetup{pdfauthor={Ari Karchmer and Mauricio Karchmer},pdftitle={A Counterexample to a Strong Form of the KRW Conjecture}}
\makeatletter
\renewcommand\section{\@startsection{section}{1}{0pt}
 {-2.1ex plus -.5ex minus -.2ex}{.75ex}{\normalfont\Large\bfseries}}
\makeatother
\newtheoremstyle{paper}{7pt}{4pt}{\itshape}{}{\bfseries}{.}{.5em}{}
\theoremstyle{paper}
\newtheorem{theorem}{Theorem}[section]
\newtheorem{lemma}[theorem]{Lemma}
\newcommand{\kw}{\mathrm{KW}}

\newcommand{\comp}{\mathbin{\diamond}}
\begin{document}
\hypersetup{pageanchor=false}
\begin{titlepage}
\centering
\vspace*{0.65in}
{\fontsize{23}{29}\selectfont\bfseries A Counterexample to a Strong Form\\of the KRW Conjecture\par}
\vspace{20pt}
\renewcommand{\thefootnote}{\fnsymbol{footnote}}
{\large Ari Karchmer\footnote{Morgan Stanley Machine Learning Research. \href{mailto:akarchmer0@gmail.com}{akarchmer0@gmail.com}}\qquad
Mauricio Karchmer\footnote{Yeshiva University. \href{mailto:mauricio.karchmer@gmail.com}{mauricio.karchmer@gmail.com}}\par}
\vspace{27pt}
{\large\bfseries Abstract\par}
\vspace{7pt}
\begin{minipage}{0.91\linewidth}
\setlength{\parskip}{10pt}
Karchmer, Raz and Wigderson asked how close the depth of the composition of two Boolean functions must be to the sum of their depths. We consider the case in which the two functions are the same.

Let $D(f)$ denote the minimum depth of a De Morgan formula computing $f$. We exhibit a family of Boolean functions $F$ on $n$ variables for which
\[
\begin{aligned}
 D(F)&=2\log n+O(\log\log n),\\
 D(F\comp F)&=3\log n+O(\log\log n).
\end{aligned}
\]
Thus the depth of the composition is asymptotically three quarters of the sum of the two depths. The corresponding minimum numbers of leaves are $n^{2+o(1)}$ for $F$ and $n^{3+o(1)}$ for $F\comp F$.

One of the strongest forms of the KRW conjecture asserts the \emph{near-additivity} of formula depth under composition. More precisely, it asserts that
\[
 D(f\comp g)\ge D(f)+D(g)-o\bigl(D(f)+D(g)\bigr).
\]
Our example disproves this form of the conjecture even for self-composition.
\end{minipage}
\end{titlepage}
\hypersetup{pageanchor=true}

\begingroup
\setlength{\parskip}{4pt plus 1pt minus 1pt}
\section{Introduction}
Let $F$ be a Boolean function of $n$ variables. Alice is given a word $u$ for which $F(u)=1$ and Bob a word $v$ for which $F(v)=0$. Their object is to find an $i$ such that $u_i\ne v_i$. This is the communication problem introduced by Karchmer and Wigderson \cite{KW}.

Suppose now that Alice and Bob are each given an $n$ by $n$ matrix. Applying $F$ to the rows of their respective matrices they obtain the words $u$ and $v$ of the preceding paragraph. They are to find an entry in which the matrices differ.

There is an \protocol{obvious protocol}. The players first find an $i$ for which $u_i\ne v_i$. Since the values of $F$ on the two rows indexed by $i$ differ, they can apply the same protocol to these rows, interchanging roles if necessary. We shall refer to the two applications of the protocol as the outer and inner games.

Suppose that Alice has several choices for her first message in the outer game. She knows her input to each of the possible inner games. Can she use this information in choosing her message? The difficulty is that Bob may have a choice of $i$ even after receiving her message. We shall see an example in which Alice can make the inner game easy for \emph{every} choice left to Bob whenever the outer game is expensive.

For Boolean functions $f$ and $g$ on $m$ and $n$ bits respectively, put
\[
 (f\comp g)(X)=f(g(X_1),\ldots,g(X_m)),\qquad X\in\{0,1\}^{m\times n}.
\]
Write $D(f)$ and $L(f)$ for the minimum depth and minimum number of literal leaves of a binary De Morgan formula for $f$. All logarithms are base two. Substitution gives $D(f\comp g)\le D(f)+D(g)$ and $L(f\comp g)\le L(f)L(g)$. Karchmer, Raz and Wigderson \cite[Question 4.1]{KRW} asked how close the depth bound is to equality. They recorded a saving of $\log\log n$ due to Pudl\'ak for the self-composition of threshold two. Here the saving is a constant fraction of the sum.

\begin{theorem}\label{main}
For infinitely many $n$ there is a Boolean function $F$ depending on all $n$ inputs such that
\[
 D(F)\ge 2\log n-O(\log\log n),\qquad
 D(F\comp F)\le 3\log n+O(\log\log n).
\]
\end{theorem}

These two inequalities suffice to disprove near-additivity, since they imply
\[
 \frac{D(F\comp F)}{2D(F)}\le \frac34+o(1).
\]

\noindent\emph{Independent work.} After completing this work, we became aware of an independent result by Claude \cite[Appendix B]{Claude}, which establishes a similar counterexample to near-additivity under self-composition. Both constructions use error-correcting codes and expansion. Claude's construction also yields a monotone counterexample and achieves a slightly sharper additive term.

Section~\ref{family} defines $F$ in terms of a table $T$. In Sections~\ref{game}--\ref{selectionproof} we develop a protocol for $F\comp F$ that works for a large family of tables. Only in Section~\ref{bounds} do we choose a particular table $T$ for which $F$ is hard. We also show there that both bounds are tight up to lower-order terms.

\par\endgroup

\section{Two protocols for the same game}\label{family}
We adapt the table problem of Chukhin, Kulikov, Mihajlin and Smal (CKMS) \cite[Lemma 6.9]{CKMS}. Put $N=2^r$. Fix a public table $T$ with $N$ rows of $N$ bits each. An $r$-bit address $a$ selects a row $T(a)$. On $n=r+N$ input bits define
\[
                    F(a,x)=[x\ne T(a)].
\]
In the Karchmer--Wigderson game $\kw_F$, Alice has $(a,x)$ with $x\ne T(a)$ and Bob has $(b,y)$ with $y=T(b)$. They must agree on a coordinate where their inputs differ. Either an address bit or a data bit will do. The table is arbitrary.

\begin{protocolfigure}{address}{The address protocol}{$2r+1$}
\item Alice sends $a$. Bob replies with one bit indicating whether $a=b$.
\item If the addresses differ, Bob sends a position $j$ where they differ. Output address position $j$.
\item If the addresses agree, Alice sends a position $i$ where $x_i\ne T(a)_i$. Output data position $i$.
\end{protocolfigure}
The last step works because Alice now knows Bob's entire word, $y=T(a)$. By the time Alice chooses $i$ in step 3, the players have already spent $r$ bits on the address. Yet Alice could have identified a mismatch with her own table row before learning anything from Bob. What if she starts there?

\begin{protocolfigure}{mismatch}{The mismatch protocol}{$2r+2+\lceil\log r\rceil$}
\item Alice chooses $i$ with $x_i\ne T(a)_i$ and sends $i$ and $x_i$.
\item Bob indicates whether $y_i=x_i$. If the bits differ, output data position $i$ and stop.
\item Otherwise Alice sends $a$. Bob sends a position $j$ with $a_j\ne b_j$. Output address position $j$.
\end{protocolfigure}
Such a $j$ exists because $T(b)_i=y_i=x_i\ne T(a)_i$. Thus even agreement at the position Alice names gives the players useful information.

\begin{center}
\begin{tabular}{@{}lcc@{}}
\toprule
Output & \protocol{Address protocol} & \protocol{Mismatch protocol}\\\midrule
Address position & $r+1+\lceil\log r\rceil$ & $2r+2+\lceil\log r\rceil$\\
Data position & $2r+1$ & $r+2$\\\bottomrule
\end{tabular}
\end{center}
The \protocol{address protocol} and the \protocol{mismatch protocol} have essentially the same worst-case cost. The expensive case is a data bit in the former and an address bit in the latter.

There is another feature of the \protocol{mismatch protocol} worth noting. Alice may have considerable freedom in choosing her first message. Any position $i$ for which $x_i\ne T(a)_i$ will do. So far we have made no use of this freedom.

\section{The game for \texorpdfstring{$F\comp F$}{F diamond F}}\label{game}
We continue to allow an arbitrary table $T$. Alice and Bob are given $n\times n$ Boolean matrices $X$ and $Y$, respectively. Recall that $n=r+N$. The first $r$ positions of an input to $F$ form the address and the remaining $N$ positions form the data word. The rows of each matrix are grouped accordingly.

We use $j\in[r]$ to index address positions and $i\in[N]$ to index data positions. Write $X_z$ and $Y_z$ for the rows in position $z$ of the two matrices. To distinguish the two groups we write
\[
\begin{aligned}
 X_j^A&=X_j,     & Y_j^A&=Y_j         &&(1\le j\le r),\\
 X_i^D&=X_{r+i}, & Y_i^D&=Y_{r+i}     &&(1\le i\le N).
\end{aligned}
\]
Applying $F$ to their respective rows, the players obtain the outer inputs $(a,x)$ and $(b,y)$, where
\[
\begin{aligned}
 a_j&=F(X_j^A), & b_j&=F(Y_j^A),\\
 x_i&=F(X_i^D), & y_i&=F(Y_i^D).
\end{aligned}
\]
Alice is given a positive input to $F\comp F$ and Bob a negative one. Thus $x\ne T(a)$ and $y=T(b)$. Their object is to find a pair $(z,w)$ for which $X_{z,w}\ne Y_{z,w}$.

An address bit $j$ gives $F(X_j^A)\ne F(Y_j^A)$, while a data bit $i$ gives $F(X_i^D)\ne F(Y_i^D)$. In either case they have found a row $z$ on which the values of $F$ differ.
\begin{protocolfigure}{twice}{The obvious protocol for $F\comp F$}{$4r+2$}
\item Play the \protocol{address protocol} (Figure~\ref{fig:address}) on $(a,x)$ and $(b,y)$ to select a row $z$.
\item Play the \protocol{address protocol} (Figure~\ref{fig:address}) on $X_z$ and $Y_z$, interchanging roles if necessary. If the answer is column $w$, output $(z,w)$.
\end{protocolfigure}

\par\noindent\textbf{Where might we save $r$ bits?}\par\nopagebreak\vspace{-4pt}
Suppose we use the \protocol{mismatch protocol} (Figure~\ref{fig:mismatch}) in the outer game and aim for a total of $3r$ bits. Omitting terms of order $\log r$, we obtain the following accounting.
\begin{center}
\begin{tabular}{@{}lcc@{}}
\toprule
Outer answer & Cost of outer game & Available for inner game\\\midrule
Data bit $i$ & $r$ & $2r$\\
Address bit $j$ & $2r$ & $r$\\\bottomrule
\end{tabular}
\end{center}
If the answer is a data bit, we can afford the \protocol{address protocol} (Figure~\ref{fig:address}) on $X_i^D$ and $Y_i^D$. The difficulty arises only when Bob asks for Alice's address and then chooses an address bit $j$.

Recall that Alice may begin with any $i$ for which $x_i\ne T(a)_i$. She knows considerably more than $(a,x)$. She knows her entire matrix $X$, and in particular her input $X_j^A$ to each of the $r$ possible inner games on address rows. Can she choose $i$ so that, whichever address position $j$ Bob subsequently chooses, the players can solve the game on $X_j^A$ and $Y_j^A$ with only $r+O(\log r)$ bits?

\section{What could make an inner game easy?}
Consider a single game for $F$. Suppose the players agree in advance on a nonempty subset $J\subseteq[N]$ of $m=O(r)$ data positions. Write its elements in increasing order as $p_1,\ldots,p_m$. If Alice has a mismatch in $J$, she need only specify its rank in $J$.

\begin{protocolfigure}{subset}{The restricted mismatch protocol for $J$}{$r+O(\log r)$}
\item Alice sends $k$ such that $x_{p_k}\ne T(a)_{p_k}$, together with $x_{p_k}$.
\item Both players set $i=p_k$ and continue from step 2 of the \protocol{mismatch protocol} (Figure~\ref{fig:mismatch}).
\end{protocolfigure}
Even if Bob requests the address, the cost is at most $\lceil\log m\rceil+2+r+\lceil\log r\rceil$ bits.

Alice can determine from her own input alone whether the \protocol{restricted mismatch protocol} for $J$ applies.

There is no guarantee that a given subset $J$ will work. For an arbitrary table $T$, Alice may have just one mismatch. In the outer game this leaves her no choice of opening position. In the inner game $J$ may miss the only mismatch.

\par\noindent\textbf{Linear codes}\par\nopagebreak\vspace{-4pt}

We cannot restrict Alice's input $x$, but we can restrict our choice of $T$. Suppose every row of $T$ belongs to an error-correcting code $C$. If $x$ is a codeword, the distance of $C$ guarantees many mismatches between $x$ and $T(a)$. If $x$ lies outside $C$, we want Alice to be able to establish this with very little communication.

Fix a binary linear code $C$ of length $N$, dimension at least $N/2$ and minimum distance at least $\delta N$, where $\delta=1/400$. We require that membership in $C$ be specified by $N/2$ parity checks of width at most 12.

A parity check requires that the bits in a specified subset of positions sum to zero modulo two. The \emph{width} of the check is the number of positions in this subset. A word belongs to $C$ if and only if it satisfies all $N/2$ checks. The bound on the width ensures that once Alice names a violated check, she can send Bob the values at all the positions it examines using at most 12 additional bits. Lemma~\ref{code} establishes the existence of such a code.

From now on, let $T$ be any table of codewords of $C$. The protocol works for every such table. In particular, $y=T(b)$ is a codeword. Alice sends one bit indicating whether $x\in C$. If $x\in C$, $x$ and $T(a)$ are distinct codewords, so Alice has at least $\delta N$ choices for $i$. The words $x$ and $y$ could be identical.

Suppose $x\notin C$. Then $x$ violates a parity check that $y$ satisfies.
\begin{protocolfigure}{check}{The violated-check protocol}{$r+O(1)$}
\item Alice sends the index of such a check and the values of the at most 12 bits of $x$ it examines.
\item Bob names a position within the check where their bits differ. The players output the corresponding data position.
\end{protocolfigure}
There are $N/2$ checks, so the index costs $r-1$ bits.

Thus Alice can either finish cheaply or choose among many mismatches. A single fixed subset $J$ may still miss them all. This suggests agreeing in advance on a family of such subsets.

\section{Can one message serve both games?}
We have seen that, unless Alice can use the \protocol{violated-check protocol}, she has at least $\delta N$ choices for her opening position $i$ in the outer game. We have also seen that, given a fixed subset $J$ of $O(r)$ data positions, if Alice happens to have a mismatch in $J$ in the inner game, the players can solve that game within the required budget of $r+O(\log r)$ bits.

Suppose that Alice and Bob agree in advance on a family of subsets $J_1,\ldots,J_N\subseteq[N]$, each of cardinality $O(r)$, with the following property. For every positive input to the inner game, almost all the subsets $J_i$ allow the players to solve that game within the required budget. By a positive input we mean a pair $(a',x')$ for which $F(a',x')=1$, or equivalently, $x'\ne T(a')$. The family of subsets is part of the protocol. The table $T$ alone determines $F$.

Alice would then have considerable freedom both in choosing a mismatch position in the outer game and in choosing a suitable subset for the inner game. Can she make both choices with a single message?

First, we must ensure that Alice can determine, from her own input, whether $J_i$ works for each of the inner games that Bob might subsequently select. Recall that Alice must choose $i$ before Bob chooses $j$. If $a_j=0$ and $b_j=1$, Bob holds the positive input to the inner game, and Alice cannot tell whether $J_i$ works for his input.

We must therefore ensure that Bob chooses $j$ with $a_j=1$ and $b_j=0$ whenever the outer game is expensive. To do so, Alice and Bob first compare the Hamming weights of their addresses. Alice need only choose a data mismatch if the weights agree.

\begin{protocolfigure}{weights}{The weight comparison protocol}{$r+O(\log r)$}
\item Alice sends $|a|$, the number of ones in $a$. Bob indicates whether $|a|=|b|$.
\item If the weights differ, Alice sends $a$. Bob names a differing address position $j$.
\item If the weights agree, return without selecting a position.
\end{protocolfigure}
When the weights agree, the comparison costs only $O(\log r)$ bits. If Bob later learns that the addresses differ, he can choose $j$ with $a_j=1$ and $b_j=0$ since distinct sets of equal size cannot contain one another.

We can now state precisely what Alice must accomplish. Assuming $x\in C$, she must find an index $i\in[N]$ satisfying both of the following conditions.
\begin{enumerate}
\item $x_i\ne T(a)_i$.
\item For every $j$ such that $a_j=1$, the subset $J_i$ works for the $j$-th inner game.
\end{enumerate}
The use of the same index $i$ in both conditions is not a typographical error. In the first condition, $i$ indexes a data position in the outer game. In the second, it indexes a member of the family $J_1,\ldots,J_N$. The key idea of the protocol is to exploit the freedom Alice has in making each of these choices to make them coincide.

Thus, by sending $i$, Alice would be saying two things at once.

The following lemma shows that Alice can indeed do so.

\begin{lemma}[Selection lemma]\label{selection}
There are subsets $J_1,\ldots,J_N$ of $[N]$, each of size $O(r)$, with the following property. For every matrix $X$ of Alice whose outer input $(a,x)$ satisfies $x\in C$ and $x\ne T(a)$, there is an index $i\in[N]$ satisfying both conditions below.
\begin{enumerate}
\item $x_i\ne T(a)_i$.
\item For every $j$ with $a_j=1$, writing $X_j^A=(a',x')$, either $x'\notin C$ or there is an $\ell\in J_i$ such that $x'_\ell\ne T(a')_\ell$.
\end{enumerate}
In fact, more than half of the indices satisfying the first condition also satisfy the second.
\end{lemma}

The family is fixed independently of both players' inputs. Alice can choose $i$ from her input alone. We postpone the proof to Section~\ref{selectionproof}.

\clearpage
\section{The improved protocol}\label{protocol}
Before receiving their matrices, Alice and Bob agree on a family satisfying Lemma~\ref{selection}. They compute their outer inputs as in Section 3. Whenever they use the \protocol{address protocol} (Figure~\ref{fig:address}) in the inner game, the player holding the positive input takes Alice's role.

\begin{protocolfigure}{composed}{The improved protocol for $F\comp F$}{$3r+O(\log r)$}
\item Alice indicates whether $x\in C$. If not, use the \protocol{violated-check protocol} (Figure~\ref{fig:check}) to find a data difference $i$. Play the \protocol{address protocol} (Figure~\ref{fig:address}) on $X_i^D$ and $Y_i^D$ and stop.
\item Run the \protocol{weight comparison protocol} (Figure~\ref{fig:weights}). If the weights differ, use the resulting position $j$ to play the \protocol{address protocol} (Figure~\ref{fig:address}) on $X_j^A$ and $Y_j^A$ and stop. If the weights agree, continue to step 3.
\item Alice chooses an index $i$ satisfying both conditions of Lemma~\ref{selection} and sends $i$ and $x_i$.
\item Bob indicates whether $y_i=x_i$. If the bits differ, play the \protocol{address protocol} (Figure~\ref{fig:address}) on $X_i^D$ and $Y_i^D$ and stop.
\item Otherwise Alice sends $a$. Bob sends $j$ with $a_j=1$ and $b_j=0$. Alice indicates whether her inner data word belongs to $C$. If so, use the \protocol{restricted mismatch protocol} (Figure~\ref{fig:subset}) with $J_i$ on $X_j^A$ and $Y_j^A$. Otherwise use the \protocol{violated-check protocol} (Figure~\ref{fig:check}) on those inputs.
\end{protocolfigure}
The players output the selected row and the column returned by the inner game. In steps 1, 2 and 4 they find a row on which the values of $F$ differ at a cost of $r+O(\log r)$ bits.

In step 5, condition 1 and Bob's reply give $T(a)_i\ne x_i=y_i=T(b)_i$. Thus $a$ and $b$ are distinct and have equal weight, so Bob can choose the required $j$. Since $a_j=1$ and $b_j=0$, Alice holds the positive input and Bob's inner data word is a codeword. If Alice's inner data word lies outside $C$, the \protocol{violated-check protocol} applies. Otherwise condition 2 guarantees a mismatch in $J_i$. Bob already knows $J_i$ from step 3, so Alice need only specify the rank of the mismatch within $J_i$ and send her bit.

The table omits additive terms of order $\log r$.\vspace{-4pt}
\begin{center}
\begin{tabular}{@{}lccc@{}}
\toprule
How the outer game ends & Outer cost & Inner cost & Total\\\midrule
Violated check or unequal weights & $r$ & $2r$ & $3r$\\
Data disagreement & $r$ & $2r$ & $3r$\\
Address disagreement after Bob's request & $2r$ & $r$ & $3r$\\\bottomrule
\end{tabular}
\end{center}\vspace{-5pt}
Thus the communication cost for $F\comp F$ is at most $3r+O(\log r)$ bits.
\section{Proof of the selection lemma}\label{selectionproof}

Consider one of the possible inner games, say the one corresponding to address position $j$ with $a_j=1$. Write Alice's input as $X_j^A=(a',x')$. If $x'\notin C$, this game imposes no condition on $i$. Otherwise $x'$ and $T(a')$ are distinct codewords, since $F(a',x')=a_j=1$. Hence the set
\[
 S_j=\{\ell\in[N]:x'_\ell\ne T(a')_\ell\}
\]
has cardinality at least $\delta N$. To satisfy condition 2 for this game, we need $J_i$ to meet $S_j$.

How many exceptions can we afford? There are at most $r$ possible inner games to consider (one for each $j$ with $a_j=1$), and at least $\delta N$ choices of $i$ satisfy condition 1. It therefore suffices to find a family such that for every $S\subseteq[N]$ with $|S|\ge\delta N$,
\begin{equation}\label{miss}
 \bigl|\{i\in[N]:J_i\cap S=\varnothing\}\bigr|<\frac{\delta N}{2r}.
\end{equation}

\par\noindent\textbf{Dispersers}\par\nopagebreak\vspace{-4pt}
Condition \eqref{miss} is a familiar property of bipartite graphs. Consider the graph whose left and right vertex sets are both $[N]$ and in which the neighborhood of each left vertex $i$ is $J_i$. The left vertices index outer data positions and the right vertices index inner data positions.

A bipartite graph with left side $L$ and right side $R$ is a \emph{$(K,\varepsilon)$-disperser} if every set of at least $K$ left vertices has more than $(1-\varepsilon)|R|$ distinct neighbors. We take
\[
 L=R=[N],\qquad K=\lceil\delta N/(2r)\rceil,\qquad \varepsilon=\delta.
\]
With these parameters, condition \eqref{miss} is equivalent to saying that the graph is a $(K,\varepsilon)$-disperser. Indeed, both conditions assert that every set of $K$ left vertices has an edge to every set of at least $\delta N$ right vertices.

For completeness, we give a short probabilistic proof of the existence of such a disperser. For each left vertex choose $q=\lceil 8r/\delta^2\rceil$ neighbors independently and uniformly with replacement, discarding repeats \cite[Appendix C]{RT}. The probability that $K$ specified neighborhoods all miss a given $S$ of size at least $\delta N$ is at most
\[
 (1-\delta)^{qK}\le e^{-\delta qK}\le e^{-4N}.
\]
There are at most $4^N$ choices of the two sets. Since $4^Ne^{-4N}<1$, some graph has the required property. Fix such a graph once and for all.

By \eqref{miss}, the possible inner games together exclude fewer than $\delta N/2$ indices. Even if every excluded index satisfies condition 1, more than half of the indices satisfying condition 1 remain. Each of them satisfies condition 2 as well. This proves the lemma.\hfill$\square$
\section{Choosing a hard table}\label{bounds}
\begin{proof}[Proof of Theorem~\ref{main}]
For every code $C$ satisfying the requirements of Section 4 and every table $T$ whose rows belong to $C$, we have given a protocol for $\kw_{F\comp F}$ using at most $3r+O(\log r)$ bits. Thus, by the Karchmer--Wigderson correspondence \cite{KW},
\[
 D(F\comp F)\le 3r+O(\log r).
\]
The existence of such a code is established in Appendix~\ref{appcode}. Fix any one of these codes. It remains to show that we can choose $T$ so that $D(F)\ge 2r-O(\log r)$. We do this by counting.

If $C$ has dimension $k$, the binary linear combinations of its $k$ basis vectors give $2^k\ge 2^{N/2}$ codewords, each of length $N$. We choose one codeword for each of the $N=2^r$ addresses. The $r$ bits of $a$ simply specify which of these $N$ words to read.

We choose distinct rows so that, starting at $(a,T(a))$, flipping any address bit or any data bit changes the value of $F$. For large $N$ each successive address has at least $|C|/2$ choices left. Thus there are at least
\[
 (|C|/2)^N\ge 2^{N^2/2-N}
\]
such tables. Two tables differing at $a$ give different functions, as witnessed by the first table's word at $a$.

We now count the functions on $n$ variables that admit a Karchmer--Wigderson protocol with at most $s$ leaves. By the KW correspondence, the binary tree, the identity of the player at each internal node and the signed variable at each leaf determine the function. We need not specify the rules by which the players choose their messages. These labels and the tree take $O(s\log n)$ bits to describe, giving at most $2^{O(s\log n)}$ functions.

For $s=cN^2/\log n$ with $c>0$ sufficiently small, this is at most $2^{N^2/4}$. Hence almost every table with distinct rows requires more than $s$ protocol leaves. Fix one such table. Since $L(F)$ equals the minimum number of protocol leaves,
\[
 D(F)\ge\log L(F)\ge 2r-O(\log r).
\]
The theorem follows since $n=N+r$ and $\log n=r+O(1)$.
\end{proof}

\par\noindent\textbf{Matching bounds}\par\nopagebreak\vspace{-4pt}
The \protocol{address protocol} (Figure~\ref{fig:address}) gives $D(F)\le 2r+1$. To see that the \protocol{improved protocol} (Figure~\ref{fig:composed}) is also optimal up to lower-order terms, fix an outer position $z$. Since $F$ depends on $z$, there are two outer inputs differing only at $z$ on which $F$ takes different values. For every other position, give both players the same fixed inner input realizing the common bit there.

Allow the inputs in row $z$ to vary subject to the two prescribed values of $F$. Restricting any protocol for $\kw_{F\comp F}$ to these inputs gives a protocol for $\kw_F$, possibly with the players interchanged. At least $L(F)$ leaves must therefore report a position in row $z$. These leaves are disjoint for distinct rows, so
\[
 L(F\comp F)\ge nL(F),\qquad D(F\comp F)\ge 3r-O(\log r).
\]
Together with $L(f)\le 2^{D(f)}$, these bounds give $L(F)=n^{2+o(1)}$ and $L(F\comp F)=n^{3+o(1)}$.

The \protocol{improved protocol} (Figure~\ref{fig:composed}) also solves strong composition \cite[Definition 1.5]{Meir}, since the two values of $F$ differ on the selected row. The ordinary game gives a matching lower bound.

\section{Consequences for KRW}
Combining Theorem~\ref{main} with the matching bounds in Section~\ref{bounds} gives
\[
  \frac{D(F\comp F)}{2D(F)}\longrightarrow\frac34,\qquad
  \frac{L(F)^2}{L(F\comp F)}=n^{1+o(1)}.
\]
Thus a universal lower bound of $D(f)+D(g)-o(D(f)+D(g))$ fails even for self-composition. The size analogue fails even allowing a subpolynomial loss. The precise loss matters in formulations of KRW \cite{G,Meir}. A bound of the form
\[
                 D(f\comp g)\ge D(f)+\varepsilon D(g)-O(1)
\]
would require $\varepsilon\le 1/2$. The construction leaves open whether any fixed positive $\varepsilon$ works, even for self-composition. Such a self-composition bound would already separate $\mathrm{P}$ from $\mathrm{NC}^1$ \cite[Theorem 5.1]{KRW}. Our example also allows a loss of $O(\log(mn))$ and leaves open formulations in which one chooses a hard inner function for each outer function.

\clearpage
\appendix
\makeatletter
\renewcommand{\@seccntformat}[1]{Appendix~\csname the#1\endcsname.\enspace}
\makeatother
\section{Existence of the code}\label{appcode}
We have left open the existence of a code $C$ with the three properties used above. Its distance and short parity checks give the protocol of Section 4. Its dimension leaves enough choices for the table $T$ in Section 8. We follow Gallager's low-density parity-check construction \cite{Gallager}.

\begin{lemma}\label{code}
For $N=2^r$ there is a binary linear code of length $N$, dimension at least $N/2$ and minimum distance at least $N/400$, specified by $N/2$ parity checks of width at most 12.
\end{lemma}
\begin{proof}
Put $K=N/2$. Give each of $2K$ coordinates six sockets and each of $K$ checks 12 sockets. Match the two sides uniformly. A check sums incident bits modulo two, with multiplicity. Since repeated occurrences of a coordinate cancel in pairs, each check has width at most 12. The kernel has dimension at least $K$.

If a word of weight $s>0$ passes, every check meeting its support receives at least two of its $6s$ sockets, so at most $3s$ checks are touched. For fixed sets of $s$ coordinates and $3s$ checks the probability that all $6s$ sockets land there is at most $(3s/K)^{6s}$ by sampling without replacement. For $1\le s\le K/200$ the probability of any such support is at most
\[
 \binom{2K}{s}\binom K{3s}(3s/K)^{6s}
 \le [54e^4(s/K)^2]^s <(0.08)^s.
\]
The sum is less than one, so some matching has no such support.
\end{proof}

\section*{Acknowledgment}
The authors discovered the initial construction after conversations with Astra 6.3. They verified and rewrote the proof and used Astra 6.3 and Opus 5.5 for assistance in writing the paper.


\begin{thebibliography}{10}
\small
\setlength{\itemsep}{3pt}
\bibitem{CKMS} N. Chukhin, A. S. Kulikov, I. Mihajlin and A. V. Smal.
\href{https://eccc.weizmann.ac.il/report/2026/348/}{Solving one of many instances is almost as hard as solving one}. ECCC TR26-348, 2026.
\bibitem{Gallager} R. G. Gallager. \href{https://luca-giuzzi.unibs.it/Research/Coding/Files/Gallager.pdf}{Low-density parity-check codes}. IRE Transactions on Information Theory 8, 1962.
\bibitem{G} D. Gavinsky, O. Meir, O. Weinstein and A. Wigderson. Toward better formula lower bounds: The composition of a function and a universal relation. SIAM Journal on Computing 46(1):114--131 (2017).
\bibitem{KRW} M. Karchmer, R. Raz and A. Wigderson.
\href{https://www.math.ias.edu/~avi/PUBLICATIONS/KarchmerRaWi1995.pdf}{Super-logarithmic depth lower bounds via the direct sum in communication complexity}. Computational Complexity 5, 1995.
\bibitem{KW} M. Karchmer and A. Wigderson. Monotone circuits for connectivity require super-logarithmic depth. SIAM Journal on Discrete Mathematics 3(2):255--265 (1990).
\bibitem{Meir} O. Meir. \href{https://doi.org/10.1137/23M158615X}{Toward better depth lower bounds: A KRW-like theorem for strong composition}. SIAM Journal on Computing 54(5):1193--1240 (2025).
\bibitem{RT} J. Radhakrishnan and A. Ta-Shma. \href{https://www.cs.tau.ac.il/~amnon/Papers/RT.siam00.pdf}{Bounds for dispersers, extractors, and depth-two superconcentrators}. SIAM Journal on Discrete Mathematics 13, 2000.
\bibitem{Claude} Claude. \href{https://github.com/anthropics/crypto-notes/blob/main/notes/000152-tight-krw-conjecture-false/tight-krw-conjecture-false.pdf}{Tight forms of the KRW conjecture are false}. Anthropic, Crypto Notes 152, 2026.
\end{thebibliography}
\end{document}